\pdfoutput=1
\documentclass[conference,compsoc]{IEEEtran}
\IEEEoverridecommandlockouts

\usepackage{tikz}
\usepackage{pgfplots}
\usepackage{pgfplotstable}
\pgfplotsset{compat=1.18}
\usepackage{svg}
\usepackage{pdftexcmds}
\makeatletter
\ifnum\pdf@shellescape=1
  \newcommand{\includefig}[2][]{\includesvg[#1]{#2}}
\else
  \newcommand{\includefig}[2][]{\includegraphics[#1]{#2.pdf}}
\fi
\makeatother
\usepackage{tabularx}
\usepackage{booktabs}
\usepackage{listings}
\usepackage{xcolor}
\usepackage[acronym]{glossaries}
\newacronym{abe}{ABE}{Attribute-Based Encryption}
\newacronym{cam20}{Cam20 scheme}{Short Threshold Dynamic Group Signatures}
\newacronym[plural=CAs,firstplural=Certification Authorities (CAs)]{ca}{CA}{Certification Authority}
\newacronym{cp-abe}{CP-ABE}{ciphertext-policy ABE}
\newacronym{cert}{CERT}{Computer Emergency Response Team}
\newacronym{circia}{CIRCIA}{Cyber Incident Reporting for
Critical Infrastructure Act}
\newacronym{cisa}{CISA}{Cybersecurity and Infrastructure Security Agency}
\newacronym{cisp}{CISP}{Cybersecurity Information Sharing Partnership}
\newacronym[plural=CSIRTs,firstplural=Computer Security Incident Response Teams (CSIRTs)]{csirt}{CSIRT}{Information Sharing and Analysis Center}
\newacronym{csirts}{CSIRTs network}{European Union CSIRTs network}
\newacronym{cssa}{CSSA}{Cyber Security Sharing and Analysis}
\newacronym[plural=DHTs,firstplural=Distributed Hash Tables (DHTs)]{dht}{DHT}{Distributed Hash Table}
\newacronym{cti}{CTI}{Cyber Threat Intelligence}
\newacronym{dactie}{DACTIE}{Decentralized, Anonymous, CTI Exchange}
\newacronym{e2e}{E2EE}{end-to-end encryption}
\newacronym{enisa}{ENISA}{European Union Agency For Cybersecurity}
\newacronym{eu-cyclone}{EU-CyCLONe}{European cyber crisis liaison organisation network}
\newacronym{hf}{HF}{Hyperledger Fabric}
\newacronym{iot}{IoT}{Internet of Things}
\newacronym{ip}{IP}{Intellectual Property}
\newacronym{ipfs}{IPFS}{Interplanetary Filesystem}
\newacronym[plural=ISACs,firstplural=Information Sharing and Analysis Centers (ISACs)]{isac}{ISAC}{Information Sharing and Analysis Center}
\newacronym{kp-abe}{KP-ABE}{key-policy ABE}
\newacronym{loc}{LoC}{Lines of Code}
\newacronym{misp}{MISP}{Malware Information Sharing Platform} 
\newacronym{mls}{MLS}{Messaging Layer Security}
\newacronym{nis2}{NIS2}{Network and Information Systems 2}
\newacronym{oid}{OIDC}{OpenID Connect}
\newacronym{oss}{OSS}{Open-Source Software}
\newacronym{otr}{OTR}{Off-the-Record}
\newacronym{pid}{PeerID}{peer identifier}
\newacronym[plural=PKIs,firstplural=Public Key Infrastructures (PKIs)]{pki}{PKI}{Public Key Infrastructure}
\newacronym{p2p}{P2P}{Peer-to-Peer}
\newacronym{pii}{PII}{Personally Identifiable Information}
\newacronym{ps16}{PS16 scheme}{Pointcheval-Sanders Signature scheme}
\newacronym{poc}{PoC}{proof-of-concept}
\newacronym{sasl}{SASL}{Simple Authentication and Security Layer}
\newacronym{sec}{SEC}{Securities and Exchange Commission}
\newacronym[plural=SMEs,firstplural=Small and Medium-sized Enterprises (SMEs)]{sme}{SME}{Small and Medium-sized Enterprise}
\newacronym{stix}{STIX}{Structured Threat Information Expression}
\newacronym[plural=SOCs,firstplural=Security Operations Centers (SOCs)]{soc}{SOC}{Security Operations Center}
\newacronym{tlp}{TLP}{Traffic Light Protocol}
\newacronym{tls}{TLS}{Transport Layer Security}
\newacronym{trl}{TRL}{Technology Readiness Level}
\newacronym{3dh}{3DH}{Triple Diffie-Hellman}
\newacronym{x3dh}{X3DH}{Extended Triple Diffie-Hellman}
\newacronym{xep}{XEP}{XMPP Extension Protocol}
\newacronym{xmpp}{XMPP}{Extensible Messaging and Presence Protocol}
\newacronym[plural=ZKPs,firstplural=Zero-Knowledge Proof (ZKPs)]{zkp}{ZKP}{Zero-Knowledge Proof}
\newacronym[plural=NIZKs,firstplural=Non-Interactive Zero-Knowledge Proofs (NIZKs)]{nizk}{NIZK}{Non-Interactive Zero-Knowledge Proof}

\usepackage[hidelinks]{hyperref}

\lstdefinestyle{console}{
    backgroundcolor=\color{lightgray}, %
    basicstyle=\ttfamily\footnotesize, %
    frame=single,                       %
    numbers=none,                      %
}
\usepackage{mathtools}
\usepackage{bbold}
\usepackage{mathptmx}
\usepackage{amsmath}
\usepackage{amsfonts}

\newcommand{\overbar}[1]{\mkern 1.5mu\overline{\mkern-1.5mu#1\mkern-1.5mu}\mkern 1.5mu}

\newcommand{\Nc}{|N_c|}
\DeclareRobustCommand{\hfull}{\tikz[baseline=-0.6ex]\fill (0,0) circle (0.55ex);}
\DeclareRobustCommand{\hhalf}{\tikz[baseline=-0.6ex]{\draw (0,0) circle (0.55ex); \fill (0,0) -- (90:0.55ex) arc (90:270:0.55ex) -- cycle;}}
\DeclareRobustCommand{\hnone}{\tikz[baseline=-0.6ex]\draw (0,0) circle (0.55ex);}

\pgfplotsset{compat=1.18}

\pgfplotsset{
    modern/.style={
        font=\small,
        axis lines=left,
        tick align=outside,
        axis line style={thick, -},
        grid style={dashed, gray!35},
        ymajorgrids=true,
        legend style={
            draw=gray!40,
            fill=white,
            rounded corners=3pt,
            font=\small
        },
        height=0.35\textwidth,
    }
}

\usepackage{scalerel}
\usetikzlibrary{svg.path}

\definecolor{orcidlogocol}{HTML}{A6CE39}
\tikzset{
  orcidlogo/.pic={
    \fill[orcidlogocol] svg{M256,128c0,70.7-57.3,128-128,128C57.3,256,0,198.7,0,128C0,57.3,57.3,0,128,0C198.7,0,256,57.3,256,128z};
    \fill[white] svg{M86.3,186.2H70.9V79.1h15.4v48.4V186.2z}
                 svg{M108.9,79.1h41.6c39.6,0,57,28.3,57,53.6c0,27.5-21.5,53.6-56.8,53.6h-41.8V79.1z M124.3,172.4h24.5c34.9,0,42.9-26.5,42.9-39.7c0-21.5-13.7-39.7-43.7-39.7h-23.7V172.4z}
                 svg{M88.7,56.8c0,5.5-4.5,10.1-10.1,10.1c-5.6,0-10.1-4.6-10.1-10.1c0-5.6,4.5-10.1,10.1-10.1C84.2,46.7,88.7,51.3,88.7,56.8z};
  }
}

\newcommand\orcidicon[1]{\href{https://orcid.org/#1}{\mbox{\scalerel*{
\begin{tikzpicture}[yscale=-1,transform shape]
\pic{orcidlogo};
\end{tikzpicture}
}{|}}}}

\usepackage{cite}
\usepackage{amsmath,amssymb,amsfonts}
\usepackage{algorithmic}
\usepackage{graphicx}
\usepackage{eso-pic}
\usepackage{textcomp}
\usepackage{xcolor}
\def\BibTeX{{\rm B\kern-.05em{\sc i\kern-.025em b}\kern-.08em
    T\kern-.1667em\lower.7ex\hbox{E}\kern-.125emX}}
\begin{document}
\AddToShipoutPictureFG*{\AtPageLowerLeft{\put(\LenToUnit{0.5\paperwidth},\LenToUnit{0.35in}){\makebox[0pt][c]{\parbox[b]{\textwidth}{\centering\fontsize{6}{7}\selectfont
\copyright~2026 IEEE. Personal use of this material is permitted. Permission from IEEE must be obtained for all other uses, in any current or future media, including reprinting/republishing this material for advertising or promotional purposes, creating new collective works, for resale or redistribution to servers or lists, or reuse of any copyrighted component of this work in other works.\\
Accepted version of the paper to appear in the 2026 IEEE Annual Computer Security Applications Conference Workshops (ACSAC Workshops).}}}}}

\title{Share the Indicators, Not the Victim: Revocably Anonymous CTI Sharing with DACTIE}

\author{
    \IEEEauthorblockN{
    Veronique Momeu \orcidicon{0009-0001-3605-4305}\IEEEauthorrefmark{1}\IEEEauthorrefmark{2},
    Fabian Pröbstle \orcidicon{0009-0002-1250-7338}\IEEEauthorrefmark{2}, and
    Alexander Giehl\orcidicon{0000-0001-7648-3895}\IEEEauthorrefmark{1}}
    \IEEEauthorblockA{\IEEEauthorrefmark{1} Fraunhofer AISEC \\ 
    firstname.lastname@aisec.fraunhofer.de}
    \IEEEauthorblockA{\IEEEauthorrefmark{2}Technical University of Munich \\
    firstname.lastname@tum.de}
    }

\maketitle

\begin{abstract}
A breached organization holds indicators that could be helpful to others, but sharing them reveals that it became a victim. Sender anonymity is a solution, yet it also lets members share malicious cyber threat intelligence (CTI) without consequence. We present DACTIE, a permissioned, decentralized CTI sharing network with revocable anonymity: a sender stays anonymous unless a threshold of specific opening authorities (archives) jointly opens its group signature. We validate its requirements in three workshops with 50 professionals from 25 organizations. DACTIE composes GossipSub, Messaging Layer Security, and threshold dynamic group signatures, and adapts them where they conflict. DACTIE delivers encrypted and signed MISP/STIX messages of up to 256\,KiB within 26\,ms on average, without latency drift over a 33-hour soak test. Unlike prior blockchain-based proposals, we also evaluate sender linkability at the network level: across 108 configurations, the mean success of a colluding first-spy adversary stays below our analytical bound. Our fully-functional Rust prototype includes the first public implementation of the signature scheme.
\end{abstract}


\section{Introduction}
Insights about threats and attacks detected by one entity could, if shared quickly enough, prevent it from succeeding against others. The most notable example of this is the defense against the WannaCry Ransomware, which happened in May 2017: When security researcher Marcus Hutchins discovered the "kill switch" domain, that information was shared almost immediately across the security community. Registering the domain halted the spread, and the shared indicators (IPs, hashes, the SMB exploit details) helped countless organizations to patch and block before being affected~\cite{hutchins_how_2017}. Those insights combined with knowledge, context, indicators, and implications are called \gls{cti}~\cite{mavroeidis_cyber_2017}. CTI sharing shifts the focus from a reactive to a proactive strategy against the growing threat landscape~\cite{alaeifar_current_2024}.

However, reporting CTI comes with risks: It can include an organization’s own security incidents and unpatched vulnerabilities. Possible threats include legal concerns regarding the vendor, competitive disadvantages, and reputational damage~\cite{wagner_cyber_2019}. 
Therefore, CTI exchange happens mostly in trusted communities, such as the European Union CSIRTs network~\cite{enisa_eu_nodate}, \glspl{isac}, and CTI-sharing programs, such as Automated Indicator Sharing (AIS), established by CISA. For AIS Abraham et al. concluded that enhancing anonymity would increase the incentive to share CTI~\cite{abraham_promoting_2025}. This holds above all for victim-reported active compromises, where the reporter's identity is itself sensitive; bulk \gls{cti} feeds do not need this protection.

To address the lack of anonymity in \gls{cti} sharing networks, we contribute both a conceptual framework and a fully functional prototype of \gls{dactie}. Since anonymity must not prevent accountability, a sender in \gls{dactie} stays anonymous only until $t$ of $n$ archives jointly open its group signature. Our contribution is at the system level: \gls{dactie} deliberately composes existing primitives, since new cryptography would weaken its security claims, and modifies them where their requirements conflict when naively combined. For example, GossipSub's topic subscriptions leak which \gls{cti} a receiver is interested in, which partitioned channels hide. Partitioned channels, however, amplify sender linkability if GossipSub's flood publishing remains enabled, and disabling flood publishing removes a defense against eclipse attacks, which can cut a publisher off from the network. \gls{dactie}'s novelty is a composition that meets all requirements at once, which no previous work achieves (Section~\ref{sec:approaches}).

\gls{dactie}'s requirements are obtained in Section~\ref{sec:ctistudy}, which gives us the baseline to situate \gls{dactie} in related work in Section~\ref{sec:approaches}. Afterward, Section~\ref{sec:concept} presents \gls{dactie}'s design and Section~\ref{sec:poc} its implementation. In Section~\ref{sec:eval} we report the evaluation results, before we conclude in Section~\ref{sec:conclusion}.

\section{DACTIE Requirements}
\label{sec:ctistudy}
Complex reporting requirements must be considered to share CTI~\cite{alaeifar_current_2024}. Legislators increasingly require companies worldwide to disclose their cybersecurity incidents within a certain time frame \cite{countryman_cybersecurity_2023, 117th_congress_hr2471_2022, cisa_cyber_2022, european_parliament_and_council_directive_2022, european_commision_nis2_2025, parliament_of_australia_security_2022, isoiec_isoiec_2022}, which significantly influenced 80\% of companies with their CTI decisions \cite{brown_sans_2024, brown_sans_2025} and resulted in our first requirement, \textbf{(R1) timeliness}.

Furthermore, we conducted a series of three full-day workshops over five months with stakeholders of a potential \gls{cti} sharing exchange. Participants were cybersecurity professionals and decision makers from industry, government, and critical infrastructure operators. In total, approximately 50 professionals from 25 organizations took part.

During the workshops, stakeholders were asked about their goals, perceived challenges, and requirements related to \gls{cti} sharing. The discussions were documented and later analyzed to identify recurring themes. We use the workshops to validate requirements that the literature establishes, not as a contribution on their own, and therefore compared these themes with published work on \gls{cti} sharing and incident reporting. The workshops also showed why anonymity matters for reporting at all: participants estimated that 90\% of incidents go unreported, citing reputational damage, loss of intellectual property, a blame culture, and reservations about state agencies, and asked for anonymity in order to share.

Table~\ref{tab:cti-goals-challenges} summarizes the main goals (G1--G9) and challenges (C1--C11) identified in the workshops. In brief, stakeholders seek improved, timely, standardized, and privacy-compliant sharing (G1--G5), support and incentives (G7--G8), and cost savings (G9). At the same time, they face legal and organizational issues around data privacy and compliance, fear of exposing sensitive infrastructure data, uncertainty about trustworthiness and value, limited participation, and substantial resource demands (C1--C11). These themes are consistent with prior work on \gls{cti} sharing and incident reporting~\cite{johnson_guide_2016,wagner_cyber_2019,fischer_exploratory_2023,murdoch_anonymity_2015,schaberreiter_quantitative_2019,homan_new_2019,zibak_cyber_2019,geras_sharing_2023}.

Some challenges, notably costs, resource demands, and responsibility allocation (C8, C10, C11), are largely organizational and cannot be solved by technical mechanisms alone. However trustworthy and privacy-preserving \gls{cti} sharing (C1, C2, C5, C7) can be answered by technical research. Addressing these issues, while ensuring that misbehaving peers can be identified and excluded even in largely anonymous environments (C3, C5, C6), is therefore central to improving adoption.

\begin{table}[t]
  \centering
  {\scriptsize
  \setlength{\tabcolsep}{2pt}
  \renewcommand{\arraystretch}{0.95}
  \caption{Goals (G) and challenges (C) for a \gls{cti} exchange network derived from the workshops.}
  \label{tab:cti-goals-challenges}
  \begin{minipage}[t]{0.48\columnwidth}
    \begin{tabularx}{\linewidth}{@{}lX@{}}
      \toprule
      \multicolumn{2}{c}{\textbf{Goals}} \\
      \midrule
      G1  & \textbf{Improved cybersecurity}: Strengthen stakeholders' posture. \\
      G2  & \textbf{Timely sharing}: Share threat info promptly. \\
      G3  & \textbf{Reduce silos}: Improve cross-organizational communication. \\
      G4  & \textbf{Privacy-compliant}: Ensure legal compliance. \\
      G5  & \textbf{Standardization}: Automate information flows. \\
      G6  & \textbf{Best practices}: Share experiences and lessons learned. \\
      G7  & \textbf{SME support}: Provide resources for SMEs. \\
      G8  & \textbf{Incentives}: Motivate participation in sharing. \\
      G9  & \textbf{Cost savings}: Reduce costs via attack prevention. \\
      \bottomrule
    \end{tabularx}
  \end{minipage}%
  \hfill%
  \begin{minipage}[t]{0.48\columnwidth}
    \begin{tabularx}{\linewidth}{@{}lX@{}}
      \toprule
      \multicolumn{2}{c}{\textbf{Challenges}} \\
      \midrule
      C1  & \textbf{Data privacy}: Lawful, privacy-preserving sharing. \\
      C2  & \textbf{Confidential data}: Fear of exposing infrastructure info. \\
      C3  & \textbf{Data quality}: Risk of false or malicious contributions. \\
      C4  & \textbf{Relevance filtering}: Extracting relevant \gls{cti} from large volumes. \\
      C5  & \textbf{Trustworthiness}: Uncertainty about data credibility. \\
      C6  & \textbf{Low participation}: Many incidents remain unreported. \\
      C7  & \textbf{Transparency}: Fear of reputational or competitive damage. \\
      C8  & \textbf{Intangible value}: Hard-to-quantify benefits. \\
      C9  & \textbf{SME support}: Insufficient resources for \glspl{sme}. \\
      C10 & \textbf{Infrastructure}: Effort to operate and maintain the network. \\
      C11 & \textbf{Responsibilities}: Unclear company vs.\ government roles. \\
      \bottomrule
    \end{tabularx}
  \end{minipage}
  }
\end{table}

We derived our four high-level requirements for DACTIE: \textbf{timeliness}, \textbf{security}, and \textbf{anonymity} while preserving \textbf{accountability} (R1--R4) and mapped them to the identified goals and challenges in Table~\ref{tab:requirements-mapping}.

\subsection{Concrete Goals}
\textbf{Decentralization.} \gls{dactie}'s CTI sharing network is decentralized for three reasons: First, its intermediary-free communication paths combined with threshold signatures, enable timeliness, integrity, authenticity, and non-repudiation. Second, due to the distribution of trust across multiple entities, the resilience against adversaries and censorship is strengthened~\cite{nardelli_hitchhikers_2025}. And third, without a centralized observer, the architecture allows our peers to interact without revealing their identities (R2). 

\textbf{Anonymity.} We have two concrete anonymity goals, derived from the notation of~\cite{kuhn2019privacynotionsanonymouscommunication}. First, $RM\overbar{O}-\left|M\right|$ ensures that no confidential infrastructure information is disclosed (consistent with $C2$). For example, if a peer would subscribe to the topic \textit{Perforce Helix Core}, it becomes apparent that this is their version control system.
Second, $SM\overbar{L}$ ensures that an origin publisher of a CTI message is unlinkable to their MemberID.
However, to achieve anonymity ($R2$) together with accountability ($R3$), \gls{dactie} provides revocable anonymity, an instance of revocable privacy~\cite{lueks_revocable_2016}.

\textbf{Accountability.} The network is accountable if any message of a misbehaving member can be traced to its \textit{MemberID}, so that the member can be sanctioned, while honest senders stay anonymous: a signature is opened only if $t$ $ARCs$ accept evidence of misbehavior.

\textbf{Security.} The communication is secure if the confidentiality, integrity and availability of a message can be guaranteed.

\begin{table}[t]
  \centering
  {\scriptsize
  \setlength{\tabcolsep}{2pt}
  \renewcommand{\arraystretch}{0.95}
  \caption{DACTIEs REQUIREMENTS (R)}
  \label{tab:requirements-mapping}
  \begin{tabularx}{\columnwidth}{lXll}
    \toprule
    Req. & Brief description & Goals & Challenges \\
    \midrule
    R1 & Timeliness: quick CTI propagation and response.
       & G1, G2, G9
       & C4, C10 \\
    R2 & Anonymity: conceal identities of network entities.
       & G3, G8
       & C1, C2, C7 \\
    R3 & Accountability: sanction misbehaving peers.
       & G1, G9
       & C3, C5, C6 \\
    R4 & Security: confidentiality, integrity and availability.
       & G1, G4
       & C1, C2, C7 \\
    \toprule
  \end{tabularx}
  }
\end{table}

\section{Related Work}
\label{sec:approaches}
The most popular open-source \gls{cti}-sharing platforms, MISP and OTX\footnote{\url{https://otx.alienvault.com/}}, were not designed for anonymity: MISP lacks anonymous sending despite an open feature request~\cite{mxm0z_feature_2024}, and OTX is centralized, so the platform can link all interactions to accounts. Table~\ref{tab:rel_work} compares the research proposals closest to \gls{dactie}.

TRADE~\cite{allouche_trade_2021} and AttriChain~\cite{shao_attriChain_2020} build on permissioned blockchains, but in TRADE a single registrar can de-anonymize members~\cite{dunnet_democratically_2022}, and in AttriChain a trusted party distributes the tracing keys. Huff and Li~\cite{huff_li_distributed_2021} provide unconditional anonymity: members can be revoked, but misbehaving senders cannot be identified. Dunnett et al.~\cite{dunnet_democratically_2022} use the same threshold group signatures as \gls{dactie}~\cite{camenisch2020short}, but leave \gls{cti} unencrypted and have not been implemented. DEALER~\cite{menges_dealer_2021} and the Ethereum-based frameworks of Dunnett et al.~\cite{dunnet_2022_trusted, dunnet_2023_blockchain, dunnet_2024_priv_share} expose pseudonymous or identified participants on a blockchain. On the Ethereum mainnet, the latter would cost a few dollars in gas fees per \gls{cti} shared or requested at 2022 prices and several hundred at peak prices~\cite{dunnet_2022_trusted, dunnet_2024_priv_share}, which the authors consider justified compared to ransomware losses, but which may make organizations hesitate to request critical information. Furthermore, the anonymity of all these blockchain-based approaches is purely cryptographic: none analyzes whether senders can be linked at the network level, e.g., as the first node to broadcast a transaction, which we evaluate for \gls{dactie} in Section~\ref{sec:eval}. Vakilinia et al.~\cite{vakilinia_privacy_2017} and Huff et al.~\cite{huff_privacy_2024} rely on a central server, which remains a single point of control and observation.

\begin{table}[t]
  \centering
  {\scriptsize
  \setlength{\tabcolsep}{3pt}
  \caption{Related work compared against DACTIE's requirements (R1--R4).}
  \label{tab:rel_work}
  \begin{tabular}{@{}llccccc@{}}
    \toprule
    Approach & Architecture & R1 & R2 & R3 & R4 & Open PoC \\
    \midrule
    TRADE~\cite{allouche_trade_2021}                  & Perm.\ blockchain & \hnone & \hhalf & \hhalf & \hhalf & -- \\
    Huff and Li~\cite{huff_li_distributed_2021}      & Perm.\ blockchain & \hhalf & \hfull & \hnone & \hhalf & -- \\
    Dunnett et al.~\cite{dunnet_democratically_2022} & Any blockchain    & \hnone & \hfull & \hfull & \hhalf & -- \\
    DEALER~\cite{menges_dealer_2021}                 & Public blockchain & \hhalf & \hhalf & \hhalf & \hfull & \checkmark \\
    Huff et al.~\cite{huff_privacy_2024}             & Central server    & \hnone & \hhalf & \hnone & \hhalf & -- \\
    \midrule
    \gls{dactie}                                     & Perm.\ P2P        & \hfull & \hfull & \hfull & \hfull & \checkmark \\
    \bottomrule
  \end{tabular}

  \vspace{3pt}
  \begin{minipage}{\columnwidth}\raggedright
  \hfull: fulfilled, \hhalf: partially, \hnone: not addressed.
  R1: end-to-end latency evaluated (\hhalf: components only or estimated).
  R2: sender is unlinkable to their identity, unless a threshold opens a signature (\hhalf: linkable pseudonyms, or one party can link).
  R3: misbehaving anonymous senders traceable by a threshold of parties (\hhalf: by one party, or only via stake/reputation).
  R4: \gls{cti} encrypted to recipients and integrity-protected (\hhalf: only one of both).
  Open PoC: publicly available implementation.
  \end{minipage}
  }
\end{table}

\section{System Design}
\label{sec:concept}
\begin{figure}
    \centering
    \includefig[width=0.5\columnwidth]{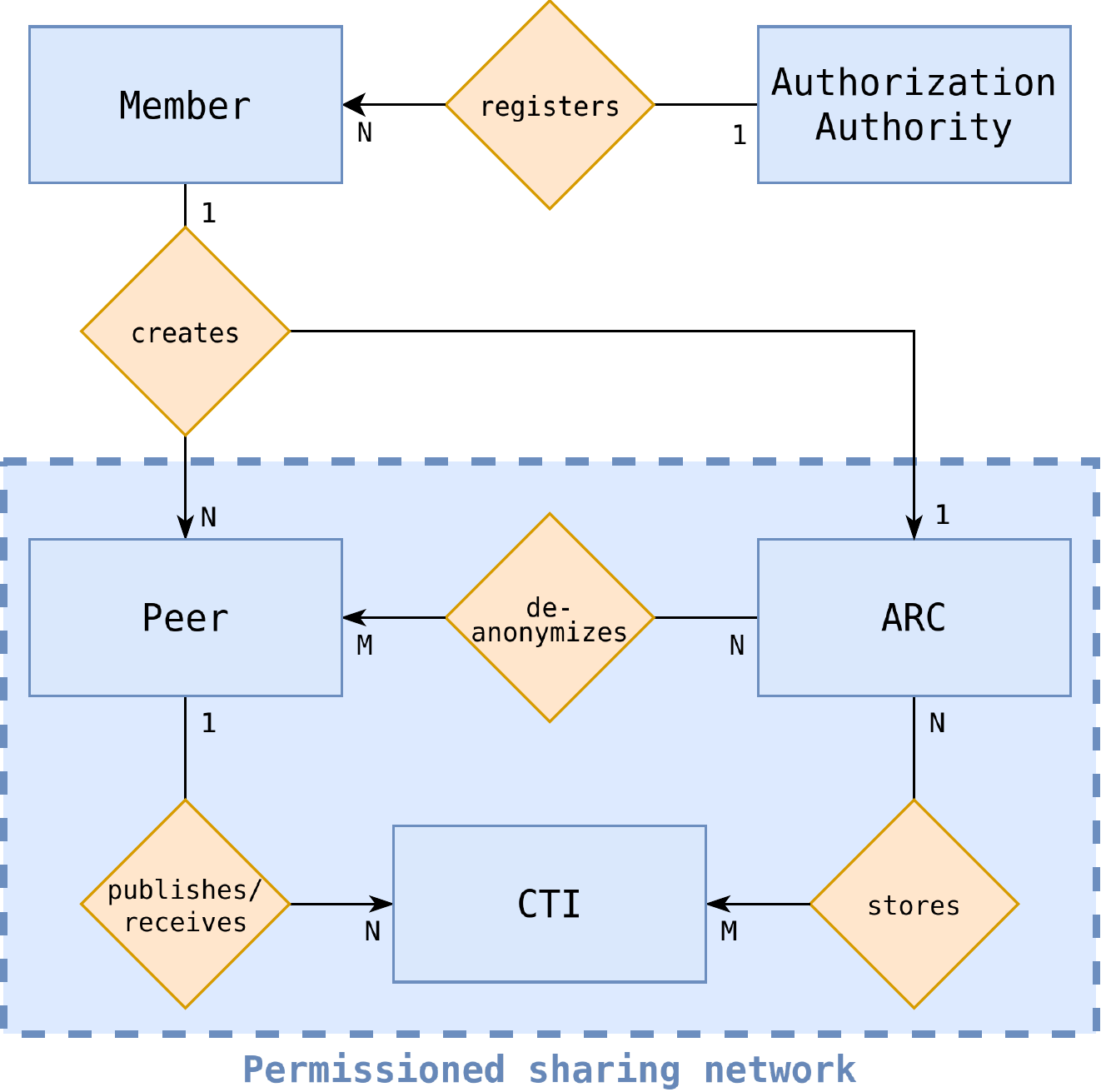}
    \caption{ERM of the peer types and their relationships.}
    \label{fig:dactie-concept-er}
\end{figure}

DACTIE is a permissioned, decentralized CTI exchange network with centralized admission, modeled in Figure~\ref{fig:dactie-concept-er}.

\textbf{Authorization Authority ($AA$).}  To the best of our knowledge, the state of the art for \gls{cti} sharing networks is that existing approaches are tied to a government entity. This view was also confirmed in discussions with an agency. To tailor our approach to \gls{cti} sharing, the initial admission to \gls{dactie} involves an authorization authority (AA). It vets and accepts new members into DACTIE and therefore, sees admissions but never the publisher of \gls{cti} messages, even though it can enroll itself as a member. For our \gls{poc} one $AA$ is sufficient. However, DACTIE can be engineered to support multiple $AAs$ in the future.

\textbf{Archives ($ARCs$).} The role of $ARCs$ is to offer message storage and efficient querying for DACTIE. The incentive to host an $ARC$ is that they get partial key material required to open the signatures of other peers. When the misbehavior of a peer is reported and the proof is sufficient, an $ARC$ can decide to contribute a partial opening computed from its key share. Once $t$ $ARCs$ have contributed, the signature is opened and the responsible member is identified. This mechanism increases overall trust in the network and accountability by preventing misuse of anonymity ($R3$).  This incentivizes organizations to offer their storage and enables \gls{sme} to participate without intense resources, tackling challenge $C9$.

\textbf{Member and Sharing Peers.} The publisher of \gls{cti} should be given the choice not to disclose their identity, which is one of the key requirements for our implementation. In our concept, we have separated the identity of the network members, called \textit{MemberID}, from the actual sharing peers, the \textit{PeerID}. Each member can operate multiple sharing peers with independent secret key pairs. The \textit{PeerIDs} cannot be directly or computationally linked to a specific \textit{MemberID}. As a result, message signing does not reveal the member's identity and supports anonymity. 

\subsection{Threat Model}
\label{sec:threat}
With the goal to name the originator, the adversary consists of admitted members who run a coalition of $c$ honest-but-curious peers, including up to $t-1$ $ARCs$. They pool what they see (a relayer's PeerID and network address) over an out-of-band channel with a common clock, making our measured success an upper bound for a real coalition. Sender anonymity is therefore a function of $c$ (Eq.~\ref{eq:psml-coalition}), bounded by admission and a cap on \textit{PeerIDs} per member (Section~\ref{sec:discussion}).%
The $AA$ is trusted for admission only: it vets members' credentials and thereby keeps, e.g., nation-state actors out of the network. A dishonest $AA$ could admit colluding members, which increases $c$, but it cannot open signatures: each member's secret key is Shamir-shared to the $ARCs$ under ElGamal encryption, and a NIZK proof lets the $AA$ verify the encrypted shares without learning them. This requires the $ARCs$' public keys to be authenticated independently of the $AA$.
Global passive adversaries are out of scope; against them, \gls{dactie} could be combined with anonymity networks such as Tor or the Nym mixnet.

\subsection{Delivery Service: GossipSub}
\label{sec:gossipsub}
As a decentralized PubSub delivery service propagating over all peers of the network, we use GossipSub~\cite{vyzovitis_gossipsub_2019}. It operates at a lower level than most messaging protocols, is mature and widely used, e.g., in Ethereum, and its resilience against Sybil and eclipse attacks has been analyzed~\cite{vyzovitisGossipSubAttackResilientMessage2020}. TAXII, in contrast, is client--server, so its server sees every client that posts to or polls a collection, and its PubSub mechanism is yet to be specified\footnote{\href{https://docs.oasis-open.org/cti/taxii/v2.1/os/taxii-v2.1-os.html}{Chapter 6 of TAXII 2.1 Specs}}. \gls{dactie} therefore carries STIX and MISP payloads over GossipSub instead.

\textbf{Source Anonymity.} Gossip protocols are designed to provide source anonymity~\cite{guerraoui2023inherent}: messages are relayed through multiple peers, so a receiver cannot tell whether its neighbor originated or only forwarded a message. Each peer forwards full messages to its $D$ mesh peers and gossips only message identifiers to others. By default, however, GossipSub flood-publishes\footnote{\href{https://docs.rs/gossipsub/latest/gossipsub/struct.GossipsubConfig.html}{https://docs.rs/.../struct.GossipsubConfig.html}}: the publisher $S$ sends a new message directly to every known peer subscribed to its channel, so any attacker among them links the message to $S$. We therefore disabled flood publishing, so that a message leaves $S$ only towards its $D$ mesh peers (Section~\ref{sec:anon}).

\textbf{Partitioned Channels.} GossipSub peers see which channels their neighbors subscribe to, which would disclose confidential infrastructure information (C2). Adopting partitioned channels from the messenger Status\footnote{\url{https://specs.status.im/spec/10}}, \gls{dactie} maps each topic to one of $C_{max}$ channels:
\begin{equation}
C = \mathcal{H}(topic\_descriptor)\mod C_{max}
    \label{eq:receiver_anon}
\end{equation}
A channel carries many topics and peers filter out those they did not subscribe to, so a subscription reveals no single topic of interest, which provides receiver message unobservability $RM\overbar{O}-\left|M\right|$. A channel carries roughly $|N| / C_{max}$ of the $N$ network peers, turning $C_{max}$ into a security parameter that trades efficiency against anonymity: $C_{max} = 1$ maximizes both $SM\overbar{L}$ and $RM\overbar{O}-\left|M\right|$ at the cost of every peer carrying every message. The two mechanisms interact: with flood publishing, smaller channels would expose $S$ further, since $S$ knows a larger share of their subscribers.

\subsection{MLS Groups}
\label{sec:mls}
All peers belong to a common \gls{mls} group owned by the $AA$, so no outsider can read the \gls{cti} broadcast in \gls{dactie}. Every payload is end-to-end encrypted with AES-GCM under a key exported from its \gls{mls} group's current epoch~\cite{rfc9420}. As some \gls{cti} is meant for a smaller audience, e.g., \gls{tlp}:AMBER reports within one sector, any peer can create private \gls{mls} groups nested inside the common group. Since commits arrive unordered in a \gls{p2p} network and can fork a group, only the group owner commits, while all other members can still propose changes.
\gls{mls} keeps these keys confidential to the current group members, and as we leave \gls{mls} unchanged, its security proofs remain valid~\cite{alwen2021modular,alwen2022insider}.

\subsection{Authentication Service: Cam20 Scheme}
\label{sec:auth}
The $AA$ assigns each member a \textit{MemberID}, whereas each sharing peer derives its \textit{PeerID} from its own Ed25519 key pair, so a \textit{PeerID} does not reveal its member. In addition, every message carries a \gls{cam20} signature~\cite{camenisch2020short}. It proves that the sender is an admitted member without revealing which one, and peers drop messages with invalid signatures. Since signing is randomized, two signatures of the same peer on the same message differ and cannot be linked. 

\textbf{Opening Procedure.} A member reports a malicious message to the $AA$, which asks all $ARCs$ to open its signature. Each $ARC$ operator decides independently under the community's sharing agreement, so a wrongful opening requires $t$ colluding $ARCs$, which our threat model excludes.

\textbf{Message Modes.} A message is either public, i.e., encrypted for the common group and sent on a channel, or private, i.e., encrypted for a private group and addressed to its GroupID. Both are anonymous by default. Where an exchange requires attribution, e.g., to build reputation, the sender signs without randomizing its credential, which is bound to its \textit{MemberID}.

\subsection{Archive Storage}
\label{sec:storage}
$ARCs$ subscribe to all channels and store every message in a database. Common-group messages are stored decrypted, so an $ARC$ can index and search them, whereas private-group messages remain ciphertext, since $ARCs$ cannot decrypt them. Peers that were offline fetch missed \gls{mls} group updates from an $ARC$, which answers only requests that carry a valid group signature. Unlike blockchain- and \gls{ipfs}-based approaches~\cite{dunnet_democratically_2022}, $ARCs$ receive messages directly via GossipSub and need neither an off-chain storage layer nor consensus: \gls{cti} messages are independent, immutable records that need no ordering, so replicas may temporarily hold different subsets of messages. Since any admitted organization can operate an $ARC$, redundant $ARCs$ keep \gls{cti} available and spare peers from relying on a single archive.

\section{Implementation}
\label{sec:poc}

The DACTIE implementation is written in 16,159 lines of pure Rust on top of openmls and rust-libp2p, including the first publicly available implementation of the \gls{cam20} adjusted to our use case. We raised GossipSub's default maximum message size from 64\,KiB, which silently dropped larger \gls{cti} such as complete MISP events, to 8\,MiB on all nodes. The code and evaluation data are available at \url{https://github.com/VeroSec/DACTIE}.

\section{Evaluation}
\label{sec:eval}

\subsection{Timeliness and Performance}
\label{sec:efficiency}
\textbf{Macrobenchmark.}
We deployed \gls{dactie} on four hosts on a switched LAN: one runs the $AA$, two run both a peer and an $ARC$ with its database, and the fourth runs two peers, of which one publishes. The publisher sends real \gls{cti} at 40 messages/s, the rate Huff and Li~\cite{huff_li_distributed_2021} estimate for critical infrastructure operators. The MISP event is from the abuse.ch MalwareBazaar feed and STIX~2.1 bundles from the MITRE ATT\&CK ICS GitHub page, each cut at object boundaries to 1--256\,KiB. Every message is MLS-encrypted, signed with \gls{cam20}, and disseminated via GossipSub. We measure the latency from publication to delivery at a peer on another host.

As Table~\ref{tab:latency} shows, the mean latency stays between 19.1 and 25.5\,ms across a 256-fold increase in payload size, and MISP and STIX are indistinguishable. Per-message work, not transport, therefore dominates the cost, independently of the \gls{cti} format. Even a complete MISP event (2.4\,MB) and the full ATT\&CK ICS feed (3.0\,MB) arrive within 105 and 118\,ms. A 33.4-hour soak test with 16\,KiB MISP events at 40 messages per second showed no latency drift across 14 million sampled deliveries, memory growth below 2\,MB per peer, and no minute without delivery. Querying an $ARC$ for missed group updates takes 105\,ms on average.

\begin{table}[t]
  \centering
  {\scriptsize
  \setlength{\tabcolsep}{6pt}
  \caption{End-to-end latency on four hosts at 40 messages per second, 5 for the complete event and feed (mean / p95 in ms, 1,000 deliveries each).}
  \label{tab:latency}
  \begin{tabular}{@{}lcc@{}}
    \toprule
    Payload & MISP & STIX \\
    \midrule
    1\,KiB   & 19.1 / 27 & 19.2 / 27 \\
    4\,KiB   & 19.5 / 27 & 19.5 / 28 \\
    16\,KiB  & 20.4 / 28 & 20.3 / 28 \\
    64\,KiB  & 21.9 / 31 & 21.6 / 30 \\
    256\,KiB & 25.5 / 33 & 25.3 / 33 \\
    Complete event / feed & 104.4 / 118 & 117.5 / 134 \\
    \bottomrule
  \end{tabular}

  \vspace{2pt}
  }
\end{table}

We know of no deployed anonymous \gls{cti}-sharing prototype to measure against. As an order-of-magnitude reference, not a controlled comparison, Thakkar et al.\ report latencies of 0.4--0.8\,s for Hyperledger Fabric at 25--125 transactions per second~\cite{thakkar_performance_2018}, the platform Huff and Li build upon~\cite{huff_li_distributed_2021}. Anonymity thus does not move \gls{dactie}'s latency outside the range in which a permissioned \gls{cti} system already operates. On the Ethereum network, GossipSub delivers 98\% of messages to all recipients within 4 seconds~\cite{psarasGossipsubMessagePropagation2024}.

\textbf{Microbenchmark.}
Former work found \gls{mls} encryption efficient~\cite{lenz2020evaluation}, and Soler et al., using the same libraries over GossipSub, measured its CPU time as negligible compared to network latency~\cite{soler_experimental_2025}. On a single core of the AMD EPYC 7763 server that also ran our anonymity experiments, signing with \gls{cam20} takes 2.7\,ms and verifying 7.6\,ms, with 226-byte signatures. For comparison, AttriChain reports 3.2\,s per signature with three tracing members~\cite{shao_attriChain_2020}, and Huff and Li 4.2\,s per zk-SNARK proof~\cite{huff_li_distributed_2021}, albeit on different hardware. Opening a signature is more expensive: since the signer is unknown, each $ARC$ computes one pairing per member and sharing peer (2.6\,ms each), and combining $t=3$ partial openings takes another 1.0\,ms each. For 500 members with one sharing peer each, an opening thus takes about 3.6\,s, which is acceptable since openings are rare.

\subsection{Anonymity}
\label{sec:anon}
\textbf{Sender-Message Unlinkability - Theoretical Bounds.}
$D$ denotes the mesh degree, i.e., the number of peers with which each peer 
maintains full-mesh connections. Let $N_c \subseteq N$ denote the subset of $N$ network nodes of size $|N_c|$, subscribed to a channel $C$, and let $S \in N_c$ denote the message source - not a peer forwarding $S$'s message. An attacker who receives the message directly from $S$ via a full-mesh connection ($\mathcal{E}_{\mathrm{dir}}$) names $S$ as the first spy. The probability of $\mathcal{E}_{\mathrm{dir}}$ is the ratio of $S$'s $D$ full-message connections to the remaining $|N_c|-1$ subscribers:
\begin{equation}
    P\!\left(\mathcal{E}_{\mathrm{dir}}\right)
    = \frac{D}{|N_c| - 1}.
    \label{eq:p_direct}
\end{equation}
Otherwise, the attacker can only guess among the $|N_c|$ subscribers. By the law of total probability, the single attacker links the message to $S$ with probability
\begin{equation}
    P_{\mathrm{SM\overbar{L}}}(c{=}1)
    = P\!\left(\mathcal{E}_{\mathrm{dir}}\right)
    + \left(1 - P\!\left(\mathcal{E}_{\mathrm{dir}}\right)\right) \frac{1}{|N_c|}
    = \frac{D+1}{|N_c|}.
    \label{eq:p_link}
\end{equation}

\textbf{Coalitions.} Eq.~\ref{eq:p_link} covers a single attacker. A coalition of $c$ peers pools which neighbor relayed the message to each of its members and when. It observes $\mathcal{E}_{\mathrm{dir}}$ if at least one colluder is among $S$'s $D$ mesh peers, which happens with probability
\begin{equation}
  P_{\mathrm{adj}}(c) = 1 - \prod_{k=1}^{c} \frac{\Nc - k - D}{\Nc - k},
  \label{eq:padj}
\end{equation}
and the coalition links the message to $S$ with probability
\begin{equation}
  P_{\mathrm{SM\overbar{L}}}(c) = P_{\mathrm{adj}}(c)
    + \bigl(1 - P_{\mathrm{adj}}(c)\bigr)\frac{1}{\Nc}.
  \label{eq:psml-coalition}
\end{equation}
For $c=1$, Eqs.~\ref{eq:padj} and~\ref{eq:psml-coalition} reduce to Eqs.~\ref{eq:p_direct} and~\ref{eq:p_link}.

\textbf{Experimental Bounds.} In 85 runs with 50 to 850 peers and $C_{max}=1$, we measured the share of peers that received a measurement message directly from its source $S$, i.e., how often a single attacker at a random position observes $\mathcal{E}_{\mathrm{dir}}$. Our GossipSub configuration uses mesh\_n\_low $=10$, mesh\_n $=12$, and mesh\_n\_high $=24$. GossipSub grafts new mesh peers only below mesh\_n\_low and prunes only above mesh\_n\_high, so every mesh size within this band is stable, with mesh\_n as a target. The bound must therefore be evaluated at $D=$ mesh\_n\_high $=24$. Eq.~\ref{eq:p_link} holds in all 85 runs, even at $D=12$: the source reached its 10 or 11 mesh peers directly. All peers ran in one process on a 64-vCPU AMD EPYC 7763 server at 40 messages/s, each with 50--100 connections to random peers over simulated links of 10--100\,ms delay by peer distance, so detours are never faster than direct links.

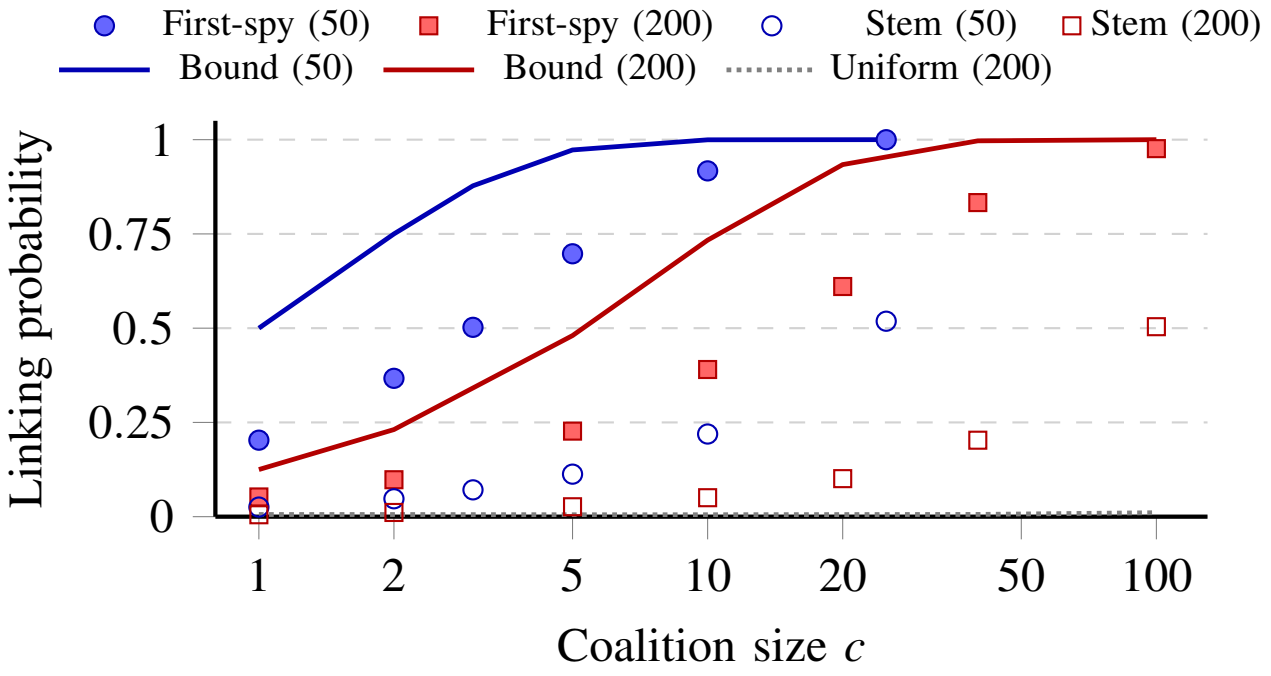
\begin{figure}[t]
    \centering
    \begin{tikzpicture}
        \begin{axis}[
            modern,
            width=0.95\columnwidth,
            height=4.2cm,
            xmode=log,
            xlabel={Coalition size $c$},
            ylabel={Linking probability},
            xmin=0.8, xmax=130,
            ymin=0, ymax=1.05,
            xtick={1, 2, 5, 10, 20, 50, 100},
            xticklabels={1, 2, 5, 10, 20, 50, 100},
            ytick={0, 0.25, 0.5, 0.75, 1},
            unbounded coords=discard,
            legend style={font=\scriptsize, at={(0.45,1.03)}, anchor=south,
                          draw=none, fill=none, column sep=1pt, row sep=-2pt,
                          nodes={inner xsep=1pt}},
            legend columns=4,
        ]
        \addplot[only marks, mark=*, mark size=1.8pt, color=blue!70!black,
                 mark options={fill=blue!60!white}]
            table[x=c, y expr={(\thisrow{N}==50 && \thisrow{D}==12) ? \thisrow{first_spy} : nan}, col sep=comma] {coalition_parsed.csv};
        \addlegendentry{First-spy (50)}
        \addplot[only marks, mark=square*, mark size=1.6pt, color=red!70!black,
                 mark options={fill=red!60!white}]
            table[x=c, y expr={(\thisrow{N}==200 && \thisrow{D}==12) ? \thisrow{first_spy} : nan}, col sep=comma] {coalition_parsed.csv};
        \addlegendentry{First-spy (200)}
        \addplot[only marks, mark=o, mark size=1.8pt, color=blue!70!black]
            table[x=c, y expr={(\thisrow{N}==50 && \thisrow{D}==12) ? \thisrow{first_spy} : nan}, col sep=comma] {coalition_stem_parsed.csv};
        \addlegendentry{Stem (50)}
        \addplot[only marks, mark=square, mark size=1.6pt, color=red!70!black]
            table[x=c, y expr={(\thisrow{N}==200 && \thisrow{D}==12) ? \thisrow{first_spy} : nan}, col sep=comma] {coalition_stem_parsed.csv};
        \addlegendentry{Stem (200)}
        \addplot[color=blue!70!black, line width=0.9pt]
            table[x=c, y expr={(\thisrow{N}==50 && \thisrow{D}==12) ? \thisrow{bound_high} : nan}, col sep=comma] {coalition_parsed.csv};
        \addlegendentry{Bound (50)}
        \addplot[color=red!70!black, line width=0.9pt]
            table[x=c, y expr={(\thisrow{N}==200 && \thisrow{D}==12) ? \thisrow{bound_high} : nan}, col sep=comma] {coalition_parsed.csv};
        \addlegendentry{Bound (200)}
        \addplot[color=gray, densely dotted, line width=0.9pt, mark=none]
            table[x=c, y expr={(\thisrow{N}==200 && \thisrow{D}==12) ? \thisrow{random} : nan}, col sep=comma] {coalition_parsed.csv};
        \addlegendentry{Uniform (200)}
\end{axis}
    \end{tikzpicture}
    \caption{Coalition attack with 12 to 24 mesh peers: mean first-spy success over five runs and the bound of Eq.~\ref{eq:psml-coalition} at $D=24$, for $|N_c|$ in parentheses.}
    \label{fig:coalition}
\end{figure}

\textbf{Coalition Attack.} We replayed coalitions of $c$ peers that name the originator with the first-spy estimator, i.e., the neighbor that relayed the message to the earliest-receiving colluder, and compared it to a uniform guess. We ran 108 configurations (Linux 6.8.0-146): $D \in \{6, 8, 10, 12\}$ with mesh\_n\_high $=2D$, $|N_c| = 50$ to $200$, and $c = 1$ to $|N_c|/2$, with five runs of 5,000 sampled coalitions each. In all of them, the mean first-spy success stays below Eq.~\ref{eq:psml-coalition} evaluated at mesh\_n\_high, and at most at 0.72 of it for coalitions of five or fewer peers. The attack clearly beats guessing (Figure~\ref{fig:coalition}): for $|N_c|=200$ and $c=1$, first-spy succeeds in 3.7\% of cases on average over all $D$, versus 0.6\% for a uniform guess.

With the implementation of Dandelion++~\cite{fanti2018dandelion++}, $S$ first passes its message along a random path (stem) of admitted peers, and only the peer at its end publishes it into GossipSub. %
In the same 108 configurations, first-spy success dropped to about the colluders' share $c/|N_c|$: 1.12 times on average, against 5.26 times without the stem. For $|N_c|=50$, it fell from 20.3\% to 2.5\% for $c=1$ and from 69.7\% to 11.3\% for $c=5$, at a median latency of 0.63\,s instead of 78\,ms in simulation (Figure~\ref{fig:coalition}).

Even if an attacker correctly linked a message to $S$'s pseudonym \textit{PeerID}, $SM\overbar{L}-P$ is still guaranteed. Members can rotate their \textit{PeerIDs}, at most $k$ per epoch (Section~\ref{sec:discussion}). The attacker could however learn $S$'s network address unless $S$ connects via Tor.

\textbf{Limitations.} These rates are residual risks, not guarantees, and grow in small communities with few publishing members. We evaluated single messages on four LAN hosts and in simulation; repeated messages, timing- and topology-aware estimators~\cite{fanti_deanonymization_nodate}, and identifying content are left to an extended version.

\textbf{Eclipse Attacks.} Disabling flood publishing (Section~\ref{sec:gossipsub}) removes one of GossipSub's defenses against eclipse attacks~\cite{vyzovitisGossipSubAttackResilientMessage2020}. We therefore let attacker peers drop every message of an honest victim peer and measured how many other honest peers still received the victim's messages, in 847 runs with 12 to 220 peers. Every attack failed when attackers made up less than 86\% of the network or when at least 10 honest peers remained; all 41 successful eclipses had at most 9 honest peers and at least 87\% attackers. The full setup and results are released with our code.

\textbf{AI-Driven Analysis.} Stylometric classifiers re-identify the authors of metadata-stripped YARA rules with 76\% accuracy~\cite{isah_anonymous_2026}: \gls{dactie} hides who sent a message, not how it is written. Conversely, a fresh \textit{PeerID} carries no reputation, so consumers must judge \gls{cti} by its content, e.g., with large language models that check its plausibility and flag reports for opening.

\subsection{Accountability and Collusion Discussion}
\label{sec:discussion}
Instead of recommending a static value for $t$, we propose a network-adaptive threshold $t$ to achieve a more efficient consensus~\cite{frank_real_2025}. In our used scheme~\cite{camenisch2020short}, no lower and upper bounds for $t$ were given. The lower bound considers corruption, fault, and collusion resistance~\cite{canetti_randomness_2000, goldwasser_fault}, while the upper bound considers availability. 

\textbf{Lower Bound.} The lower bound of $t$ can be derived from the observed composition of the set of $ARCs$.
Let $n_{\mathrm{ARC}} = |{ARC}|$ denote the total number of $ARCs$, and let $G = \{G_1, G_2, \ldots, G_k\}$ be a partition of $n_{\mathrm{ARC}}$ into $k$ coalitions of peers sharing a common interest (e.g. market membership), which we expect to be more prone to collusion.
Define the \textit{dominant coalition size} as $g = \max_{i \in [k]} |G_i|$.
The threshold must satisfy $t \geq g+1$ to prevent the dominant coalition~$G_i$~---~with $|G_i| = g$~---~from unilaterally satisfying the opener quorum.

\textbf{Upper Bound.} With the total number of openers $n_{\mathrm{ARC}}$ as the practical upper bound, the admissible range for the threshold is $g + 1 \leq t \leq n_{\mathrm{ARC}} - 1$.
Raising $t$ to $n_{\mathrm{ARC}} - 1$ reduces availability, as more openers must actively coordinate to produce a valid opening.

Unlike in a permissionless network, $ARCs$ cannot be created as Sybils to reach $t$: the $AA$ admits them, their identities are public, and every new $ARC$ requires all members to renew their key material, since each Shamir share is encrypted for each $ARC$.

\textbf{Data Quality.} Signatures prove the origin of \gls{cti}, never its accuracy, and no \gls{cti} system can guarantee quality. What \gls{dactie} adds is sanction: opening one signature exposes every \textit{PeerID} of the responsible member at once. \textit{PeerIDs} cannot be minted freely: each needs one of $k$ slots per member and epoch~\cite{teranishi2004k, cryptoeprint:2006/454}, proven by an unlinkable tag that the $AA$ accepts once and expires with the epoch, so $m$ colluding members run at most $mk$ sharing peers.

\section{Conclusion}
\label{sec:conclusion}
\gls{dactie} shows that \gls{cti} sharing can be anonymous and accountable at once, without a blockchain: a sender stays anonymous unless $t$ of $n$ $ARCs$ jointly open its signature, and real \gls{cti} arrives within 26\,ms on average. Without flood publishing, colluding first-spy adversaries stay below our analytical bound in all 108 configurations, and a Dandelion++ stem phase lowers their success to about the colluders' share. Future work will extend this anonymity to \gls{cti} content and network addresses.

\section*{Acknowledgment}
This research was partially funded by the Agentur für Innovation in der Cybersicherheit GmbH (Cyberagentur), which did not interfere in the research process or its results.

We thank Kilian Glas for early design feedback, Natacha Crooks for insights into dynamic thresholds, and Nadine Christ for unlinkability discussions.

\bibliographystyle{IEEEtran}
\bibliography{MyLibrary}

\begin{thebibliography}{10}
\providecommand{\url}[1]{#1}
\csname url@samestyle\endcsname
\providecommand{\newblock}{\relax}
\providecommand{\bibinfo}[2]{#2}
\providecommand{\BIBentrySTDinterwordspacing}{\spaceskip=0pt\relax}
\providecommand{\BIBentryALTinterwordstretchfactor}{4}
\providecommand{\BIBentryALTinterwordspacing}{\spaceskip=\fontdimen2\font plus
\BIBentryALTinterwordstretchfactor\fontdimen3\font minus
  \fontdimen4\font\relax}
\providecommand{\BIBforeignlanguage}[2]{{%
\expandafter\ifx\csname l@#1\endcsname\relax
\typeout{** WARNING: IEEEtran.bst: No hyphenation pattern has been}%
\typeout{** loaded for the language `#1'. Using the pattern for}%
\typeout{** the default language instead.}%
\else
\language=\csname l@#1\endcsname
\fi
#2}}
\providecommand{\BIBdecl}{\relax}
\BIBdecl

\bibitem{hutchins_how_2017}
\BIBentryALTinterwordspacing
M.~Hutchins, ``How to {Accidentally} {Stop} a {Global} {Cyber} {Attacks},'' May
  2017. [Online]. Available:
  \url{https://malwaretech.com/2017/05/how-to-accidentally-stop-a-global-cyber-attacks.html}
\BIBentrySTDinterwordspacing

\bibitem{mavroeidis_cyber_2017}
\BIBentryALTinterwordspacing
V.~Mavroeidis and S.~Bromander, ``\BIBforeignlanguage{en}{Cyber {Threat}
  {Intelligence} {Model}: {An} {Evaluation} of {Taxonomies}, {Sharing}
  {Standards}, and {Ontologies} within {Cyber} {Threat} {Intelligence}},'' in
  \emph{\BIBforeignlanguage{en}{2017 {European} {Intelligence} and {Security}
  {Informatics} {Conference} ({EISIC})}}.\hskip 1em plus 0.5em minus
  0.4em\relax Athens: IEEE, Sep. 2017, pp. 91--98. [Online]. Available:
  \url{http://ieeexplore.ieee.org/document/8240774/}
\BIBentrySTDinterwordspacing

\bibitem{alaeifar_current_2024}
\BIBentryALTinterwordspacing
P.~Alaeifar, S.~Pal, Z.~Jadidi, M.~Hussain, and E.~Foo, ``Current approaches
  and future directions for {Cyber} {Threat} {Intelligence} sharing: {A}
  survey,'' \emph{Journal of Information Security and Applications}, vol.~83,
  p. 103786, Jun. 2024. [Online]. Available:
  \url{https://www.sciencedirect.com/science/article/pii/S2214212624000899}
\BIBentrySTDinterwordspacing

\bibitem{wagner_cyber_2019}
\BIBentryALTinterwordspacing
T.~D. Wagner, K.~Mahbub, E.~Palomar, and A.~E. Abdallah,
  ``\BIBforeignlanguage{en}{Cyber threat intelligence sharing: {Survey} and
  research directions},'' \emph{\BIBforeignlanguage{en}{Computers \&
  Security}}, vol.~87, p. 101589, Nov. 2019. [Online]. Available:
  \url{https://linkinghub.elsevier.com/retrieve/pii/S016740481830467X}
\BIBentrySTDinterwordspacing

\bibitem{enisa_eu_nodate}
\BIBentryALTinterwordspacing
ENISA, ``{EU} incident response and cyber crisis management.'' [Online].
  Available:
  \url{https://www.enisa.europa.eu/topics/eu-incident-response-and-cyber-crisis-management}
\BIBentrySTDinterwordspacing

\bibitem{abraham_promoting_2025}
\BIBentryALTinterwordspacing
C.~Abraham, F.~Bélanger, and S.~Daultrey, ``Promoting research on cyber threat
  intelligence sharing in ecosystems,'' \emph{Journal of Cybersecurity},
  vol.~11, no.~1, p. tyaf016, Jan. 2025. [Online]. Available:
  \url{https://doi.org/10.1093/cybsec/tyaf016}
\BIBentrySTDinterwordspacing

\bibitem{countryman_cybersecurity_2023}
\BIBentryALTinterwordspacing
V.~A. Countryman, ``Cybersecurity {Risk} {Management}, {Strategy},
  {Governance}, and {Incident} {Disclosure},'' p. 186, Jul. 2023. [Online].
  Available: \url{https://www.sec.gov/newsroom/press-releases/2023-139}
\BIBentrySTDinterwordspacing

\bibitem{117th_congress_hr2471_2022}
\BIBentryALTinterwordspacing
117th Congress, ``H.{R}.2471 - {Consolidated} {Appropriations} {Act}, 2022,''
  Mar. 2022. [Online]. Available:
  \url{https://www.congress.gov/bill/117th-congress/house-bill/2471/text}
\BIBentrySTDinterwordspacing

\bibitem{cisa_cyber_2022}
\BIBentryALTinterwordspacing
CISA, ``Cyber {Incident} {Reporting} for {Critical} {Infrastructure} {Act} of
  2022 ({CIRCIA}),'' 2022. [Online]. Available:
  \url{https://www.cisa.gov/topics/cyber-threats-and-advisories/information-sharing/cyber-incident-reporting-critical-infrastructure-act-2022-circia}
\BIBentrySTDinterwordspacing

\bibitem{european_parliament_and_council_directive_2022}
\BIBentryALTinterwordspacing
E.~P.~a. Council, ``Directive ({EU}) 2022/2555 of the {European} {Parliament}
  and of the {Council} of 14 {December} 2022 on measures for a high common
  level of cybersecurity across the {Union}, amending {Regulation} ({EU}) {No}
  910/2014 and {Directive} ({EU}) 2018/1972, and repealing {Directive} ({EU})
  2016/1148 ({NIS} 2 {Directive}) ({Text} with {EEA} relevance),'' Dec. 2022.
  [Online]. Available:
  \url{https://eur-lex.europa.eu/legal-content/EN/TXT/?uri=CELEX%3A32022L2555&qid=1675336594166}
\BIBentrySTDinterwordspacing

\bibitem{european_commision_nis2_2025}
\BIBentryALTinterwordspacing
E.~Commision, ``{NIS2} {Directive}: new rules on cybersecurity of network and
  information systems,'' Jan. 2025. [Online]. Available:
  \url{https://digital-strategy.ec.europa.eu/en/policies/nis2-directive}
\BIBentrySTDinterwordspacing

\bibitem{parliament_of_australia_security_2022}
\BIBentryALTinterwordspacing
P.~of~Australia, ``Security {Legislation} {Amendment} ({Critical}
  {Infrastructure} {Protection}) {Act} 2022,'' Apr. 2022. [Online]. Available:
  \url{https://www.legislation.gov.au/C2022A00033/asmade/text}
\BIBentrySTDinterwordspacing

\bibitem{isoiec_isoiec_2022}
\BIBentryALTinterwordspacing
ISO/IEC, ``{ISO}/{IEC} 27001:2022,'' 2022. [Online]. Available:
  \url{https://www.iso.org/standard/27001}
\BIBentrySTDinterwordspacing

\bibitem{brown_sans_2024}
\BIBentryALTinterwordspacing
R.~Brown and A.~Sfakianakis, ``\BIBforeignlanguage{en}{{SANS} {CTI} {Survey}
  2024: {Managing} the {Evolving} {Threat} {Landscape}},'' SANS, Tech. Rep.,
  May 2024. [Online]. Available:
  \url{https://www.sans.org/white-papers/2024-cti-survey-managing-evolving-threat-landscape/}
\BIBentrySTDinterwordspacing

\bibitem{brown_sans_2025}
\BIBentryALTinterwordspacing
------, ``\BIBforeignlanguage{en}{{SANS} 2025 {CTI} {Survey}: {Navigating}
  {Uncertainty} in {Today}’s {Threat} {Landscape}},'' SANS, Tech. Rep., May
  2025. [Online]. Available: \url{http://bit.ly/3UktUkd}
\BIBentrySTDinterwordspacing

\bibitem{johnson_guide_2016}
\BIBentryALTinterwordspacing
C.~S. Johnson, M.~L. Badger, D.~A. Waltermire, J.~Snyder, and C.~Skorupka,
  ``\BIBforeignlanguage{en}{Guide to {Cyber} {Threat} {Information}
  {Sharing}},'' National Institute of Standards and Technology, Tech. Rep. NIST
  SP 800-150, Oct. 2016. [Online]. Available:
  \url{https://nvlpubs.nist.gov/nistpubs/SpecialPublications/NIST.SP.800-150.pdf}
\BIBentrySTDinterwordspacing

\bibitem{fischer_exploratory_2023}
\BIBentryALTinterwordspacing
D.~Fischer, C.~Sauerwein, M.~Werchan, and D.~Stelzer,
  ``\BIBforeignlanguage{en}{An {Exploratory} {Study} on the {Use} of {Threat}
  {Intelligence} {Sharing} {Platforms} in {Germany}, {Austria} and
  {Switzerland}},'' in \emph{\BIBforeignlanguage{en}{Proceedings of the 18th
  {International} {Conference} on {Availability}, {Reliability} and
  {Security}}}.\hskip 1em plus 0.5em minus 0.4em\relax Benevento Italy: ACM,
  Aug. 2023, pp. 1--7. [Online]. Available:
  \url{https://dl.acm.org/doi/10.1145/3600160.3600185}
\BIBentrySTDinterwordspacing

\bibitem{murdoch_anonymity_2015}
\BIBentryALTinterwordspacing
S.~Murdoch and N.~Leaver, ``\BIBforeignlanguage{en}{Anonymity vs. {Trust} in
  {Cyber}-{Security} {Collaboration}},'' in
  \emph{\BIBforeignlanguage{en}{Proceedings of the 2nd {ACM} {Workshop} on
  {Information} {Sharing} and {Collaborative} {Security}}}.\hskip 1em plus
  0.5em minus 0.4em\relax Denver Colorado USA: ACM, Oct. 2015, pp. 27--29.
  [Online]. Available: \url{https://dl.acm.org/doi/10.1145/2808128.2808134}
\BIBentrySTDinterwordspacing

\bibitem{schaberreiter_quantitative_2019}
\BIBentryALTinterwordspacing
T.~Schaberreiter, V.~Kupfersberger, K.~Rantos, A.~Spyros, A.~Papanikolaou,
  C.~Ilioudis, and G.~Quirchmayr, ``\BIBforeignlanguage{en}{A {Quantitative}
  {Evaluation} of {Trust} in the {Quality} of {Cyber} {Threat} {Intelligence}
  {Sources}},'' in \emph{\BIBforeignlanguage{en}{Proceedings of the 14th
  {International} {Conference} on {Availability}, {Reliability} and
  {Security}}}.\hskip 1em plus 0.5em minus 0.4em\relax Canterbury CA United
  Kingdom: ACM, Aug. 2019, pp. 1--10. [Online]. Available:
  \url{https://dl.acm.org/doi/10.1145/3339252.3342112}
\BIBentrySTDinterwordspacing

\bibitem{homan_new_2019}
\BIBentryALTinterwordspacing
D.~Homan, I.~Shiel, and C.~Thorpe, ``\BIBforeignlanguage{en}{A {New} {Network}
  {Model} for {Cyber} {Threat} {Intelligence} {Sharing} using {Blockchain}
  {Technology}},'' in \emph{\BIBforeignlanguage{en}{2019 10th {IFIP}
  {International} {Conference} on {New} {Technologies}, {Mobility} and
  {Security} ({NTMS})}}.\hskip 1em plus 0.5em minus 0.4em\relax CANARY ISLANDS,
  Spain: IEEE, Jun. 2019, pp. 1--6. [Online]. Available:
  \url{https://ieeexplore.ieee.org/document/8763853/}
\BIBentrySTDinterwordspacing

\bibitem{zibak_cyber_2019}
\BIBentryALTinterwordspacing
A.~Zibak and A.~Simpson, ``\BIBforeignlanguage{en}{Cyber {Threat} {Information}
  {Sharing}: {Perceived} {Benefits} and {Barriers}},'' in
  \emph{\BIBforeignlanguage{en}{Proceedings of the 14th {International}
  {Conference} on {Availability}, {Reliability} and {Security}}}.\hskip 1em
  plus 0.5em minus 0.4em\relax Canterbury CA United Kingdom: ACM, Aug. 2019,
  pp. 1--9. [Online]. Available:
  \url{https://dl.acm.org/doi/10.1145/3339252.3340528}
\BIBentrySTDinterwordspacing

\bibitem{geras_sharing_2023}
\BIBentryALTinterwordspacing
T.~Geras and T.~Schreck, ``\BIBforeignlanguage{en}{Sharing {Communities}: {The}
  {Good}, the {Bad}, and the {Ugly}},'' in
  \emph{\BIBforeignlanguage{en}{Proceedings of the 2023 {ACM} {SIGSAC}
  {Conference} on {Computer} and {Communications} {Security}}}.\hskip 1em plus
  0.5em minus 0.4em\relax Copenhagen Denmark: ACM, Nov. 2023, pp. 2755--2769.
  [Online]. Available: \url{https://dl.acm.org/doi/10.1145/3576915.3623144}
\BIBentrySTDinterwordspacing

\bibitem{nardelli_hitchhikers_2025}
\BIBentryALTinterwordspacing
M.~Nardelli, F.~D. Sclavis, and M.~Iezzi, ``A {Hitchhiker}'s {Guide} to
  {Privacy}-{Preserving} {Digital} {Payment} {Systems}: {A} {Survey} on
  {Anonymity}, {Confidentiality}, and {Auditability},'' Oct. 2025,
  arXiv:2505.21008 [cs]. [Online]. Available:
  \url{http://arxiv.org/abs/2505.21008}
\BIBentrySTDinterwordspacing

\bibitem{kuhn2019privacynotionsanonymouscommunication}
\BIBentryALTinterwordspacing
C.~Kuhn, M.~Beck, S.~Schiffner, E.~Jorswieck, and T.~Strufe, ``On privacy
  notions in anonymous communication,'' 2019. [Online]. Available:
  \url{https://arxiv.org/abs/1812.05638}
\BIBentrySTDinterwordspacing

\bibitem{lueks_revocable_2016}
W.~Lueks, M.~Everts, and J.-H. Hoepman, ``Revocable {Privacy}: {Principles},
  {Use} {Cases}, and {Technologies},'' in \emph{Privacy {Technologies} and
  {Policy} ({APF} 2015)}, ser. Lecture {Notes} in {Computer} {Science}, vol.
  9484.\hskip 1em plus 0.5em minus 0.4em\relax Springer, 2016, pp. 124--143.

\bibitem{mxm0z_feature_2024}
\BIBentryALTinterwordspacing
mxm0z, ``\BIBforeignlanguage{en}{Feature {Request}: {Anonymization} of {Org}
  {Names} within {Sharing} {Groups} · {Issue} \#10019 · {MISP}/{MISP}},''
  Oct. 2024. [Online]. Available:
  \url{https://github.com/MISP/MISP/issues/10019}
\BIBentrySTDinterwordspacing

\bibitem{allouche_trade_2021}
\BIBentryALTinterwordspacing
Y.~Allouche, N.~Tapas, F.~Longo, A.~Shabtai, and Y.~Wolfsthal, ``Trade: trusted
  anonymous data exchange: threat sharing using blockchain technology,'' Mar.
  2021, arXiv:2103.13158 [cs]. [Online]. Available:
  \url{http://arxiv.org/abs/2103.13158}
\BIBentrySTDinterwordspacing

\bibitem{shao_attriChain_2020}
\BIBentryALTinterwordspacing
W.~Shao, C.~Jia, Y.~Xu, K.~Qiu, Y.~Gao, and Y.~He, ``Attrichain: Decentralized
  traceable anonymous identities in privacy-preserving permissioned
  blockchain,'' \emph{Computers and Security}, vol.~99, p. 102069, 2020.
  [Online]. Available:
  \url{https://www.sciencedirect.com/science/article/pii/S0167404820303424}
\BIBentrySTDinterwordspacing

\bibitem{dunnet_democratically_2022}
\BIBentryALTinterwordspacing
K.~Dunnett, S.~Pal, Z.~Jadidi, G.~D. Putra, and R.~Jurdak, ``A democratically
  anonymous and trusted architecture for cti sharing using blockchain,'' in
  \emph{2022 International Conference on Computer Communications and Networks
  (ICCCN)}, 2022, pp. 1--7. [Online]. Available:
  \url{https://doi.org/10.1109/ICCCN54977.2022.9868919}
\BIBentrySTDinterwordspacing

\bibitem{huff_li_distributed_2021}
\BIBentryALTinterwordspacing
P.~Huff and Q.~Li, ``\BIBforeignlanguage{en}{A {Distributed} {Ledger} for
  {Non}-attributable {Cyber} {Threat} {Intelligence} {Exchange}},'' in
  \emph{\BIBforeignlanguage{en}{Security and {Privacy} in {Communication}
  {Networks}}}, J.~Garcia-Alfaro, S.~Li, R.~Poovendran, H.~Debar, and M.~Yung,
  Eds.\hskip 1em plus 0.5em minus 0.4em\relax Cham: Springer International
  Publishing, 2021, vol. 398, pp. 164--184, series Title: Lecture Notes of the
  Institute for Computer Sciences, Social Informatics and Telecommunications
  Engineering. [Online]. Available:
  \url{https://link.springer.com/10.1007/978-3-030-90019-9_9}
\BIBentrySTDinterwordspacing

\bibitem{camenisch2020short}
\BIBentryALTinterwordspacing
J.~Camenisch, M.~Drijvers, A.~Lehmann, G.~Neven, and P.~Towa, ``Short threshold
  dynamic group signatures,'' in \emph{International conference on security and
  cryptography for networks}.\hskip 1em plus 0.5em minus 0.4em\relax Springer,
  2020, pp. 401--423. [Online]. Available:
  \url{https://doi.org/10.1007/978-3-030-57990-6_20}
\BIBentrySTDinterwordspacing

\bibitem{menges_dealer_2021}
\BIBentryALTinterwordspacing
F.~Menges, B.~Putz, and G.~Pernul, ``{DEALER}: decentralized incentives for
  threat intelligence reporting and exchange,'' \emph{International Journal of
  Information Security}, vol.~20, pp. 741--761, 2021. [Online]. Available:
  \url{https://link.springer.com/10.1007/s10207-020-00528-1}
\BIBentrySTDinterwordspacing

\bibitem{dunnet_2022_trusted}
\BIBentryALTinterwordspacing
K.~Dunnett, S.~Pal, G.~D. Putra, Z.~Jadidi, and R.~Jurdak, ``A trusted,
  verifiable and differential cyber threat intelligence sharing framework using
  blockchain,'' in \emph{2022 IEEE International Conference on Trust, Security
  and Privacy in Computing and Communications (TrustCom)}, 2022, pp.
  1107--1114. [Online]. Available:
  \url{https://doi.org/10.1109/TrustCom56396.2022.00152}
\BIBentrySTDinterwordspacing

\bibitem{dunnet_2023_blockchain}
\BIBentryALTinterwordspacing
K.~Dunnett, S.~Pal, Z.~Jadidi, and R.~Jurdak, ``A blockchain-based framework
  for scalable and trustless delegation of cyber threat intelligence,'' in
  \emph{2023 IEEE International Conference on Blockchain and Cryptocurrency
  (ICBC)}, 2023, pp. 1--9. [Online]. Available:
  \url{https://doi.org/10.1109/ICBC56567.2023.10174885}
\BIBentrySTDinterwordspacing

\bibitem{dunnet_2024_priv_share}
\BIBentryALTinterwordspacing
K.~Dunnett, S.~Pal, Z.~Jadidi, V.~Dedeoglu, and R.~Jurdak, ``Priv-share: A
  privacy-preserving framework for differential and trustless delegation of
  cyber threat intelligence using blockchain,'' \emph{Computer Networks}, vol.
  252, p. 110686, 2024. [Online]. Available:
  \url{https://www.sciencedirect.com/science/article/pii/S1389128624005188}
\BIBentrySTDinterwordspacing

\bibitem{vakilinia_privacy_2017}
I.~Vakilinia, D.~K. Tosh, and S.~Sengupta, ``Privacy-preserving cybersecurity
  information exchange mechanism,'' in \emph{2017 {International} {Symposium}
  on {Performance} {Evaluation} of {Computer} and {Telecommunication} {Systems}
  ({SPECTS})}, 2017, pp. 1--7.

\bibitem{huff_privacy_2024}
P.~Huff, S.~Massengale, T.~V.~X. Phuong, and S.~N.~G. Gourisetti, ``A
  {Privacy}-{Preserving} {Cyber} {Threat} {Intelligence} {Sharing} {System},''
  in \emph{2024 {IEEE} 6th {International} {Conference} on {Trust}, {Privacy}
  and {Security} in {Intelligent} {Systems}, and {Applications} ({TPS}-{ISA})},
  2024, pp. 49--58.

\bibitem{vyzovitis_gossipsub_2019}
\BIBentryALTinterwordspacing
D.~Vyzovitis and Y.~Psaras, ``Gossipsub: A secure pubsub protocol for
  unstructured, decentralised p2p overlays,'' \emph{Proceedings of the Protocol
  Labs TechRep, PL-TechRep-gossipsub-v0}, 2019. [Online]. Available:
  \url{https://research.protocol.ai/blog/2019/a-new-lab-for-resilient-networks-research/PL-TechRep-gossipsub-v0.1-Dec30.pdf}
\BIBentrySTDinterwordspacing

\bibitem{vyzovitisGossipSubAttackResilientMessage2020}
\BIBentryALTinterwordspacing
D.~Vyzovitis, Y.~Napora, D.~McCormick, D.~Dias, and Y.~Psaras, ``{{GossipSub}}:
  {{Attack-Resilient Message Propagation}} in the {{Filecoin}} and {{ETH2}}.0
  {{Networks}}.'' [Online]. Available: \url{http://arxiv.org/abs/2007.02754}
\BIBentrySTDinterwordspacing

\bibitem{guerraoui2023inherent}
\BIBentryALTinterwordspacing
R.~Guerraoui, A.-M. Kermarrec, A.~Kucherenko, R.~Pinot, and S.~Voitovych, ``On
  the inherent anonymity of gossiping,'' \emph{arXiv preprint
  arXiv:2308.02477}, 2023. [Online]. Available:
  \url{https://arxiv.org/pdf/2308.02477}
\BIBentrySTDinterwordspacing

\bibitem{rfc9420}
\BIBentryALTinterwordspacing
R.~Barnes, B.~Beurdouche, R.~Robert, J.~Millican, E.~Omara, and K.~Cohn-Gordon,
  ``{The Messaging Layer Security (MLS) Protocol},'' RFC 9420, Jul. 2023.
  [Online]. Available: \url{https://www.rfc-editor.org/info/rfc9420}
\BIBentrySTDinterwordspacing

\bibitem{alwen2021modular}
J.~Alwen, S.~Coretti, Y.~Dodis, and Y.~Tselekounis, ``Modular design of secure
  group messaging protocols and the security of mls,'' in \emph{Proceedings of
  the 2021 ACM SIGSAC Conference on Computer and Communications Security},
  2021, pp. 1463--1483.

\bibitem{alwen2022insider}
\BIBentryALTinterwordspacing
J.~Alwen, D.~Jost, and M.~Mularczyk, ``On the insider security of mls,'' in
  \emph{Annual International Cryptology Conference}.\hskip 1em plus 0.5em minus
  0.4em\relax Springer, 2022, pp. 34--68. [Online]. Available:
  \url{https://doi.org/10.1145/3460120.3484820}
\BIBentrySTDinterwordspacing

\bibitem{thakkar_performance_2018}
\BIBentryALTinterwordspacing
P.~Thakkar, S.~Nathan, and B.~Viswanathan,
  ``\BIBforeignlanguage{en}{Performance {Benchmarking} and {Optimizing}
  {Hyperledger} {Fabric} {Blockchain} {Platform}},'' in
  \emph{\BIBforeignlanguage{en}{2018 {IEEE} 26th {International} {Symposium} on
  {Modeling}, {Analysis}, and {Simulation} of {Computer} and
  {Telecommunication} {Systems} ({MASCOTS})}}.\hskip 1em plus 0.5em minus
  0.4em\relax Milwaukee, WI: IEEE, Sep. 2018, pp. 264--276. [Online].
  Available: \url{https://ieeexplore.ieee.org/document/8526892/}
\BIBentrySTDinterwordspacing

\bibitem{psarasGossipsubMessagePropagation2024}
\BIBentryALTinterwordspacing
Y.~Psaras, ``Gossipsub {{Message Propagation Latency}} - {{Networking}} -
  {{Ethereum Research}}.'' [Online]. Available:
  \url{https://ethresear.ch/t/gossipsub-message-propagation-latency/19982}
\BIBentrySTDinterwordspacing

\bibitem{lenz2020evaluation}
\BIBentryALTinterwordspacing
S.~Lenz, ``Evaluation of the messaging layer security protocol: A performance
  and usability study,'' 2020. [Online]. Available:
  \url{https://www.diva-portal.org/smash/get/diva2:1388449/FULLTEXT01.pdf}
\BIBentrySTDinterwordspacing

\bibitem{soler_experimental_2025}
\BIBentryALTinterwordspacing
D.~Soler, C.~Dafonte, M.~Fernández-Veiga, A.~F. Vilas, and F.~J. Nóvoa,
  ``\BIBforeignlanguage{en}{Experimental {Analysis} of {Efficiency} of the
  {Messaging} {Layer} {Security} for {Multiple} {Delivery} {Services}},'' Feb.
  2025, arXiv:2502.18303 [cs]. [Online]. Available:
  \url{http://arxiv.org/abs/2502.18303}
\BIBentrySTDinterwordspacing

\bibitem{fanti2018dandelion++}
G.~Fanti, S.~B. Venkatakrishnan, S.~Bakshi, B.~Denby, S.~Bhargava, A.~Miller,
  and P.~Viswanath, ``Dandelion++ lightweight cryptocurrency networking with
  formal anonymity guarantees,'' \emph{Proceedings of the ACM on Measurement
  and Analysis of Computing Systems}, vol.~2, no.~2, pp. 1--35, 2018.

\bibitem{fanti_deanonymization_nodate}
G.~Fanti and P.~Viswanath, ``\BIBforeignlanguage{en}{Deanonymization in the
  {Bitcoin} {P2P} {Network}},'' in \emph{\BIBforeignlanguage{en}{Advances in
  Neural Information Processing Systems (NeurIPS)}}, vol.~30, 2017.

\bibitem{isah_anonymous_2026}
U.~R. Isah, L.~Bobelin, and P.~Berthom{\'e}, ``Anonymous {YARA} rules are not
  anonymous,'' arXiv:2605.26791, 2026.

\bibitem{frank_real_2025}
\BIBentryALTinterwordspacing
R.~Frank, O.~Lomeli, N.~Giridharan, S.~Ponnapalli, M.~K. Aguilera, and
  N.~Crooks, ``Real life is uncertain. consensus should be too!'' in
  \emph{Proceedings of the 2025 Workshop on Hot Topics in Operating Systems},
  ser. HotOS '25.\hskip 1em plus 0.5em minus 0.4em\relax New York, NY, USA:
  Association for Computing Machinery, 2025, p. 80–87. [Online]. Available:
  \url{https://doi.org/10.1145/3713082.3730374}
\BIBentrySTDinterwordspacing

\bibitem{canetti_randomness_2000}
\BIBentryALTinterwordspacing
R.~Canetti, E.~Kushilevitz, R.~Ostrovsky, and A.~Rosén, ``Randomness versus
  fault-tolerance,'' vol.~13, no.~1, pp. 107--142. [Online]. Available:
  \url{http://link.springer.com/10.1007/s001459910005}
\BIBentrySTDinterwordspacing

\bibitem{goldwasser_fault}
\BIBentryALTinterwordspacing
M.~Ben-Or, S.~Goldwasser, and A.~Wigderson, ``Completeness theorems for
  non-cryptographic fault-tolerant distributed computation,'' in
  \emph{Proceedings of the Twentieth Annual ACM Symposium on Theory of
  Computing}, ser. STOC '88.\hskip 1em plus 0.5em minus 0.4em\relax New York,
  NY, USA: Association for Computing Machinery, 1988, p. 1–10. [Online].
  Available: \url{https://doi.org/10.1145/62212.62213}
\BIBentrySTDinterwordspacing

\bibitem{teranishi2004k}
\BIBentryALTinterwordspacing
I.~Teranishi, J.~Furukawa, and K.~Sako, ``{$k$}-times anonymous authentication
  (extended abstract),'' in \emph{Advances in Cryptology -- ASIACRYPT 2004},
  ser. Lecture Notes in Computer Science, vol. 3329.\hskip 1em plus 0.5em minus
  0.4em\relax Springer, 2004, pp. 308--322. [Online]. Available:
  \url{https://iacr.org/archive/asiacrypt2004/33290305/33290305.pdf}
\BIBentrySTDinterwordspacing

\bibitem{cryptoeprint:2006/454}
\BIBentryALTinterwordspacing
J.~Camenisch, S.~Hohenberger, M.~Kohlweiss, A.~Lysyanskaya, and M.~Meyerovich,
  ``How to win the clone wars: Efficient periodic {$n$}-times anonymous
  authentication,'' Cryptology {ePrint} Archive, Paper 2006/454, 2006.
  [Online]. Available: \url{https://eprint.iacr.org/2006/454}
\BIBentrySTDinterwordspacing

\end{thebibliography}

\section*{LLM Usage Statement}
The system design, prototype, and experiments are the authors' own work. LLMs were used for manuscript and implementation refinements and to write additional evaluation scripts. The authors reviewed all outputs and code, and validated its results against the measured data.

\end{document}